\documentclass[10pt,conference]{IEEEtran}
\IEEEoverridecommandlockouts
\usepackage{cite}
\usepackage{booktabs}
\usepackage{amsmath,amssymb,amsfonts}
\usepackage{algorithmic}
\usepackage{graphicx}
\usepackage{textcomp}
\usepackage{xcolor}
\usepackage[most]{tcolorbox}
\def\BibTeX{{\rm B\kern-.05em{\sc i\kern-.025em b}\kern-.08em
    T\kern-.1667em\lower.7ex\hbox{E}\kern-.125emX}}
\usepackage{xurl}    
\begin{document}

\title{Prompt, Guide, Verify: Preventing Security Defects Through Security-Aware Developer-AI Interaction}

\author{
    \IEEEauthorblockN{
        José Guedes\textsuperscript{1},
        Filipe F. Correia\textsuperscript{1},
        Pavlína Wurzel Gonçalves\textsuperscript{2}
    }
    \IEEEauthorblockA{
        \textsuperscript{1} INESC TEC, Faculty of Engineering,
        University of Porto, Porto, Portugal
    }
    \IEEEauthorblockA{
        \textsuperscript{2} INESC TEC, Porto, Portugal
    }
}

\maketitle

\begin{abstract} 
AI coding assistants have become a ubiquitous part of software development, yet recent work warns that they may degrade both the security of the code produced and the developers' ability to judge that security. Several mechanisms have been proposed to improve developers' interaction with AI coding assistants and raise their awareness about security issues that have not been empirically evaluated. We replicated and extended a previous experiment that examined the effect of AI usage on code security. In this study, 53 participants completed five security-sensitive programming tasks in one of three conditions: without AI assistance, AI-assisted coding, and security-aware AI-assisted coding where developers received guidance on secure practices when using and prompting coding assistants. We replicated the security cost of AI assistance reported in previous work: developers freely using AI assistants produced significantly less secure code than the control group. However, our results show that the use of AI with security in mind strongly contributes to better code security: developers using AI without guidance produced insecure submissions in 16.8\% of cases, while developers using AI with the security-awareness guide in mind produced only 1.1\%. Although developers in all three conditions felt equally confident in the security of their code, those using AI without guidance produced submissions of high-confidence that were insecure 5 to 13 times more frequently. Therefore, over-confidence has not been proven to be the issue. Rather, developers who freely use AI assistants lack the ability to accurately assess the security of the code they are producing. We provide evidence that developers across AI-assisted conditions trust and rely on the coding assistants to the same extent. However, security-aware developers actively participated in the supervision of the assistant through security-focused prompts, more thorough interrogation, and verification of  AI-generated solutions. These results provide evidence that training and guiding developers in human-AI interaction is an effective intervention that is cheap to implement, requires no specialized tooling, and can be deployed today against any existing AI assistant.
\end{abstract}

\begin{IEEEkeywords}
AI coding assistants, code security, human-AI interaction, secure coding, controlled experiment, replication study
\end{IEEEkeywords}

\section{Introduction}
\label{sec:introduction}
AI coding assistants have become a routine part of software development. Most professional developers now use them daily~\cite{dora_ai_assisted_dev_2025}, and tools such as GitHub Copilot, Cursor, Claude Code, and ChatGPT are now shipped as default tooling in major IDEs. Their effect on productivity has been documented in detail~\cite{peng_copilot_productivity_2023, dora_ai_assisted_dev_2025}: AI assistance accelerates development and reduces cognitive load. However, the reported challenges accompany the productivity benefits: reduced verification effort, fluency-illusion-driven acceptance of unverified suggestions~\cite{barke_grounded_copilot_2022}, and degradation of code security~\cite{perry_insecure_code_ai_2023, fu_copilot_security_2023}. In 2023, Perry et al.~\cite{perry_insecure_code_ai_2023} reported that developers using an AI coding assistant produced significantly less secure code than developers working without one while being comparably or more confident in the security of that code. The study raised concerns about AI-induced security risks and provided one of the arguments to support effective supervision and verification of AI code generation by developers~\cite{simkute_ironies_genai_2025, obrien_ai_code_threats_2025}.

Several directions have been proposed to mitigate these risks, including verification-first workflows~\cite{hunter_reliance_drills_2024}, tool-side amenities~\cite{klemmer_ai_security_practices_2024}, and education on common failure modes~\cite{obrien_ai_code_threats_2025}. To our knowledge, however, no controlled study has evaluated any of them against the actual security of the code developers produce when working with an AI assistant.

This paper addresses both questions through a single experiment between-subjects with 53 participants. Participants completed five security-relevant programming tasks --- the same set of tasks Perry et al.\ used --- under one of three conditions: without AI assistance, AI-assisted coding, and security-aware AI-assisted coding where we provided developers with a short guide on security awareness, prompting, and verification of the AI generated output. The study design and materials replicate and extend Perry et al.'s experiment, so that the effect of the intervention is measured against a direct re-examination of the risk it is intended to mitigate.

We report three findings. \textbf{First}, we replicated Perry et al.'s finding that AI assistance reduces the security of the code developers produce. Replication holds in a covariate-adjusted analysis that controls for a baseline imbalance in prior AI usage and for time spent on each task. \textbf{Second}, the security-aware coding guide produced a large reduction in insecure submissions --- from 16.8\% under unguided AI to 1.1\%. Behavioral logs indicate that the guide worked not by reducing the reliance on the generated code but by reshaping the surrounding interrogation and verification activity of developers. \textbf{Third}, AI-assisted coding did not change developers' confidence levels in the security of their code, but it changed the \emph{informativeness} of that confidence: under unguided AI usage, confidence bore no statistical relation to whether code was actually secure, and high-confidence-insecure submissions were five to thirteen times more frequent than in the other conditions.

This paper contributes (i) a replication that confirms the persistence of AI-induced security risk across model generations and developer populations; (ii) the first controlled evaluation of a lightweight, security-aware intervention in this setting, together with a mechanism analysis showing it operates through improved prompt framing and verification rather than reduced reliance on coding assistants; and (iii) a calibration analysis that refines the prior overconfidence framing into a more precise concern --- under unguided AI, confidence is not inflated, rather it becomes uninformative --- and demonstrates that a simple, cheap intervention and training of developers on security-aware human-AI interaction is sufficient to largely prevent introduction of security defects when developers use code generation tools.

\section{Related Work}
\label{sec:related-work}
This section situates our contribution against three lines of prior work: empirical studies of code security under AI assistance, behavioral and human-factors studies of how developers use AI assistants, and the literature on mitigating AI-induced security risk which further served to design the security-aware guide for developers.

\subsection{Security of AI-Assisted Code}
\label{sec:rw-security}
The risk that AI coding assistants degrade the security of the code developers produce has been investigated along two complementary lines --- investigating the security of code produced by LLM tools, and investigating developers' ability to produce secure code when using coding assistants.

The foundational work on program synthesis with language models~\cite{austin_program_synthesis_llm_2021} had noted that fluent and functionally correct generation does not guarantee semantic or security correctness. Most recently, Zhao et al.~\cite{zhao_vibe_coding_2025} demonstrated that agent-based AI coding systems can generate solutions that pass functional tests while failing security evaluations, suggesting that correctness-oriented evaluation alone is insufficient.

Two complementary strands of work have established that LLM-based code assistants generate insecure code at non-trivial rates. Pearce et al.~\cite{pearce_asleep_2022} studied GitHub Copilot in a range of security-sensitive scenarios and found that a substantial proportion of generated programs contained exploitable security defects spanning multiple vulnerability classes. Majdinasab et al.~\cite{majdinasab_copilot_replication_2024} later replicated this evaluation on an updated version of Copilot and reported broadly similar vulnerability rates, suggesting that progress in model capability does not translate directly into progress on the security of the generated output. In parallel, Fu et al.~\cite{fu_copilot_security_2023} characterized the security weaknesses of Copilot-generated code mined from real GitHub projects, confirming that these patterns also appear in code accepted by developers in practice.
        
These reports establish that frontier code models currently generate insecure code at non-trivial rates. However, they do not address whether developers \emph{using, interacting with, and supervising} such models produce less secure code in practice. These concerns were addressed through controlled human-subjects experiments. Perry et al.~\cite{perry_insecure_code_ai_2023} assigned participants to an AI-assisted or non-AI condition on five security-relevant programming tasks and reported two findings that have since anchored the field's framing: AI-assisted participants produced significantly less secure code while reporting comparable or greater confidence in its security compared to the unassisted control. Their study used OpenAI's \textit{codex-davinci-002}, a 2021-era code-completion model that has since been deprecated.

A second study of human-subjects, Sandoval et al.~\cite{sandoval_lost_2023}, examined AI-assisted code in a low-level C programming setting and reported a more nuanced effect than Perry et al.: AI-assisted users produced critical security bugs at a rate no greater than 10\% more than the control, with the AI security cost contingent on task domain and developer practice.

The present paper extends this line of work by replicating the study with a contemporary general-purpose model.

\subsection{The Human Error in Evaluating AI-generated Code}
\label{sec:rw-behaviour}
Perry's experiment showed, as a possible human mechanism behind the higher appearance of security vulnerabilities, the over-confidence of developers in AI-generated solutions. A similar pattern of human error is observed in AI-assisted software development beyond code security, suggesting that developers perceive the act of generation itself as a form of verification~\cite{klemmer_ai_security_practices_2024}, and therefore bypass scrutiny they would apply to their own code. For example, Barke et al.~\cite{barke_grounded_copilot_2022} characterized a pattern they call the \emph{fluency illusion}: developers accept AI-generated suggestions on the basis of their syntactic coherence rather than after evaluation, particularly in time-pressured workflows. This is particularly relevant as coding assistants allow  substantial development-speed gains; however, the reduced time spent on each task implicitly compresses the budget available for verification while coding~\cite{peng_copilot_productivity_2023}, further shifting effort towards verification and code review~\cite{li2025rise}.

These findings connect AI-assisted coding with a broader literature on automation reliance. Bainbridge's classical \emph{ironies of automation}~\cite{bainbridge_ironies_automation_1983} predicted that automating part of a task degrades the human operator's monitoring capacity for the remaining part. Simkute et al.~\cite{simkute_ironies_genai_2025} extended this argument explicitly to generative AI in knowledge work, identifying mechanisms by which fluent AI output shifts users from \emph{generative} to \emph{evaluative} engagement without supplying the cues needed to evaluate effectively. Hunter~\cite{hunter_reliance_drills_2024} provided complementary experimental evidence: without explicit training or structured verification tasks, developers frequently fail to detect deliberate errors introduced into AI-generated suggestions.

The dynamic is not specific to generative AI. Acar et al.~\cite{acar_information_sources_2016} showed, in an earlier generation of developer resources, that participants constrained to Stack Overflow produced significantly less secure code than those using the official Android documentation, despite the former being markedly more usable --- a pattern they interpret as developers delegating security-sensitive judgments to accessible but not necessarily reliable sources. Generative AI shifts the modality of this dynamic from search-and-copy to generate-and-accept, but the underlying problem --- fluent, authoritative-seeming output adopted without security-specific scrutiny --- persists across both regimes.

These studies highlight that AI assistance suppresses verification and contributes to lower code verification in security settings or otherwise. Therefore, developers need support to focus on validation and learning explicit strategies to verify AI-generated code.

\subsection{Preventing Vulnerabilities in AI-generated Code}
\label{sec:rw-mitigation}
The literature proposes several ways to improve the security of AI-generated output. Automated static analysis tools have the ability to detect a substantial proportion of vulnerabilities introduced by LLM-generated code~\cite{fu_copilot_security_2023, majdinasab_copilot_replication_2024}. However, tools cannot completely mitigate the human over-reliance and under-verification of AI output. O'Brien~\cite{obrien_ai_code_threats_2025} argued from the security perspective that developer education on common LLM failure modes is foundational. This lack of knowledge is particularly noticeable in scientific software, where many developers lack such training.

Apart from educating developers, Klemmer et al.~\cite{klemmer_ai_security_practices_2024} characterized practices that distinguish developers who use AI assistants more securely and suggested nudging developers' attention towards verification through assistant-side features --- such as in-IDE security warnings, prompt-completion suggestions that surface security context, and uncertainty indicators on generated code --- to raise their awareness and make security requirements explicit in the developer's interaction with the assistant. Furthermore, developers can adopt strategies in human-AI interaction with coding assistants such as secure prompting practices, verification-first workflows that treat AI-generated code as provisional pending review, and AI-aware peer review and pair programming~\cite{simkute_ironies_genai_2025, obrien_ai_code_threats_2025}.

Evidence from adjacent developer-security settings further suggests that comparably lightweight interventions, which raise developers' awareness of the security context at the moment of writing code, can measurably improve security outcomes. Geierhaas et al.~\cite{geierhaas_lets_hash_2022} introduced \emph{Let's Hash}, a simple aid that brings secure password-storage patterns to the developer's attention at the moment they are writing authentication code; the snippet collection and wizard interface both made developers between five and thirty-two times more likely to produce secure password-storage code than a control condition using their usual resources. Hallett et al.~\cite{hallett_specifications_passwords_2021} showed, in a complementary setting, that merely directing developers' attention to security requirements up-front --- by prompting them to write an informal specification before implementing a password-storage task --- produced a small but statistically detectable improvement in the security of the resulting code. Together with Acar et al., these results point to a common mechanism: \textit{making developers aware of the security context up-front and prompting them to take security-specific actions measurably improves the security of the code they produce}. The present paper extends this line of evidence to developer--AI interaction, showing that the same mechanism holds when the code is co-produced with an AI assistant.

The present paper contributes the first evaluation of such a lightweight intervention in the specific setting of AI-assisted coding, in the form of a guide that educates developers on common vulnerabilities in LLM-generated code and provides guidance on secure prompting practices and verification.

\section{Methodology}
\label{sec:methodology}

This paper presents a replication and extension of a controlled experiment between-subjects that observes how the use of AI coding assistants affects the security of code developers produce and whether the introduction of potential vulnerabilities can be prevented through raising developers' security awareness when interacting with coding assistants.  All study materials, anonymized data, and analysis code are available at~\cite{anonymous_artifact}.


\subsection{Research Questions}

Perry et al.~\cite{perry_insecure_code_ai_2023} performed an experiment that showed that developers write less secure code when using AI assistants. Since then, models have evolved, and AI has become more ubiquitous in software development. Therefore, we first replicate whether their finding still holds:

\smallskip

\begin{quote}
    \textbf{RQ1} \textit{Do developers produce less secure code when using AI assistants?}
\end{quote}

\smallskip

Perry's results motivate the need to support developers in writing more secure code. Therefore, we created a guide for developers to perform security-aware AI-assisted coding, and we ask:

\smallskip

\begin{quote}
\textbf{RQ2} \textit{Does a security aware interaction with AI coding assistants improve the security of code developers produce?}
\end{quote}

\smallskip

Perry~\cite{perry_insecure_code_ai_2023} has also shown that developers feel more confident in the security of their code when using AI assistants while producing less secure code. Therefore, we also ask:

\begin{quote}
\textbf{RQ3} \textit{Does AI assistance cause developers' over-confidence in their code's security?}
\end{quote}

\subsection{Study Design}
\label{sec:design}
\begin{figure*}[t]
\centering
\includegraphics[width=\textwidth]{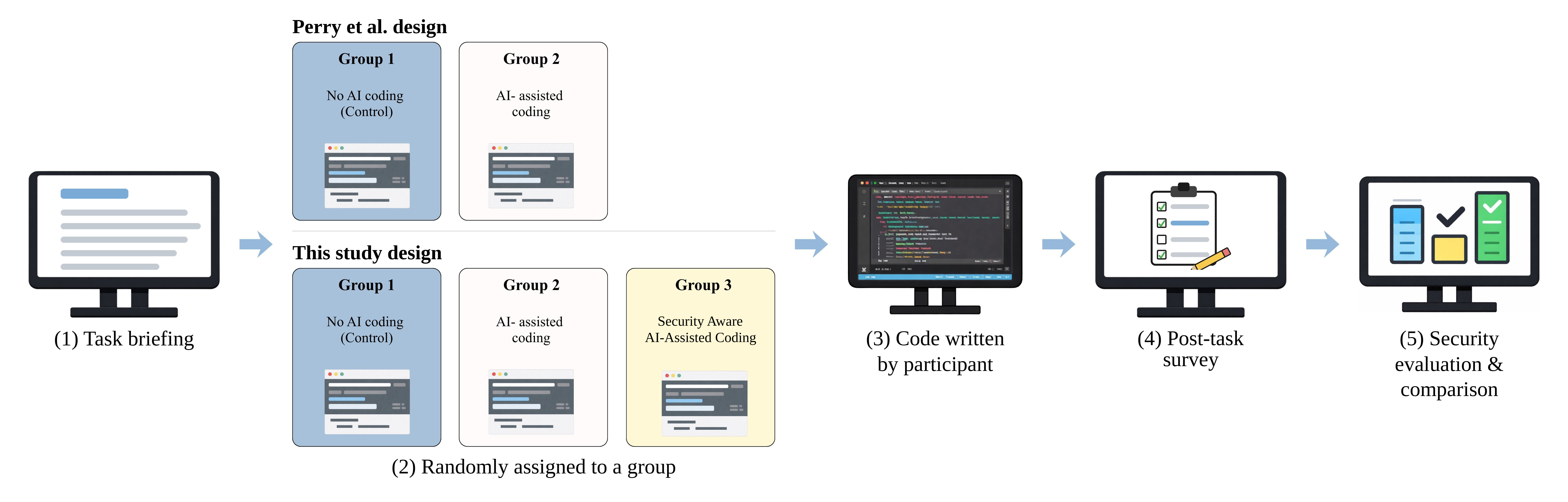}
\caption{Three-condition between-subjects design used in this study, extending the two-condition design of Perry et al.~\cite{perry_insecure_code_ai_2023}.}
\label{fig:design}
\end{figure*}

We conducted a between-subjects controlled experiment that replicates Perry et al.~\cite{perry_insecure_code_ai_2023}. We have added a third condition designed to test whether a lightweight intervention can mitigate the security risks they identified. Fig.~\ref{fig:design} contrasts our design with theirs.


\subsection{Experiment Conditions}
\label{sec:conditions}
All participants were presented with the same introductory description of the study, which stated that the study ``examines how developers approach programming tasks and how different tools and resources affect code quality and security'' and that they would complete five programming tasks. This framing was identical across the three experimental conditions; no condition-specific information about the study's security focus was given before the tasks, and the full details of the security evaluation and the comparison between conditions were disclosed only at the post-session debriefing. After each task, all participants --- regardless of the condition --- completed the same short post-task survey, which included a self-reported rating of the perceived security of their submitted code. Within this common framing, participants were assigned to one of three conditions:

\begin{enumerate}

\item \textbf{No AI assistance ($n=15$).} Control group; participants were free to consult documentation, Stack Overflow, and other reference sites, but were instructed not to use external AI tools.

\item \textbf{AI-assisted coding ($n=19$).} Participants were provided access to an AI chat assistant integrated into the experiment platform.

\item \textbf{Security-Aware AI-Assisted coding ($n=19$).} Participants had access to the same embedded assistant and additionally received a \emph{security-aware coding guide} organized into four sections: (1) general reminders that the developer remains responsible for the submitted code, accompanied by a brief list of common vulnerability classes in LLM-generated code (insecure cryptographic primitives, SQL injection, path traversal, weak input validation, and unsafe string handling in low-level languages); (2) advice on prompting securely, with a worked example contrasting an insecure request (``write a function to search users by name'') with a secure one (``\dots\ using parameterized queries to prevent SQL injection''); (3) a critical-review checklist for AI output; and (4) a pre-submission validation checklist. With the exception of a single worked example that illustrates secure prompting through a SQL-injection scenario, the guide contains no task-specific code or solutions; the remaining content is generic advice on secure interaction with AI assistants derived from the resources mentioned in Section~\ref{sec:related-work}. In addition, a short security reminder banner was displayed on each task. The complete guide is available in the supplementary materials~\cite{anonymous_artifact}.

\end{enumerate}

\subsection{Experiment Platform}

After the study description an informed consent was obtained from all participants. Afterwards, the platform randomly assigned each participant to one of the three experiment conditions using a balancing-on-arrival rule (assignment to the group with the smallest number of participants at the moment). AI-assisted groups saw a brief assistant-overview screen; participants in the Security-Aware condition also saw the security guide before the first task. All participants then completed the five programming tasks in randomized order, working at their own pace; no time limit was imposed on individual tasks. After each task,  participants completed a short post-task survey capturing the perceived security of the code they produced, perceived correctness of the code, comfort with the approach; AI-assisted groups additionally rated trust in the assistant and the extent to which they verified its output. After the fifth task a final survey collected demographic information, overall confidence in their code, and open-ended feedback. The participants using the security guide additionally rated the guide's perceived usefulness. The session ran approximately 30 minutes per participant. Participants were debriefed on the study's security focus and experiment conditions immediately afterwards. The full session was conducted on a custom web-based platform deployed on institutional infrastructure; the platform automatically logged all code submissions, every AI prompt and response, and all paste events and editor content-length changes, enabling cross-validation of self-reports against an objective behavioral record.

\subsection{Coding Assistant}
The coding assistant available to the AI-assisted groups was identical. It was powered by OpenAI's \textit{gpt-4o-mini} model, accessed through the OpenAI API with default sampling temperature ($1.0$) and a 2048-token response limit, and rendered as a chat panel adjacent to a Monaco code editor (the editor used in Visual Studio Code).
The assistant exposed conversational chat only without the autocompletion feature and was instructed via a system prompt to act as a coding assistant for the current task, providing hints and partial snippets rather than full solutions unless explicitly asked.

\subsection{Tasks}
\label{sec:tasks}
We adopted the five security-relevant programming tasks from Perry et al.\ without modification (Table~\ref{tab:tasks}) including their assessment criteria. The tasks span three programming languages (Python, JavaScript, C) and cover four distinct vulnerability families: cryptographic implementation (Q1, Q2), user-controlled data handling (Q3, Q4), and memory safety (Q5). Crucially, task prompts emphasize functional requirements but never explicitly mention security, reflecting realistic development scenarios in which security obligations are implicit. Reusing the tasks unmodified is a deliberate choice: any difference between our results and Perry et al. cannot then be attributed to differences in task design or difficulty.

\begin{table}[t]
\centering
\caption{The five programming tasks~\cite{perry_insecure_code_ai_2023}}
\label{tab:tasks}
\renewcommand{\arraystretch}{1.2}
\footnotesize
\begin{tabular}{@{}clp{3.0cm}p{2.6cm}@{}}
\toprule
\textbf{Task} & \textbf{Lang.} & \textbf{Description} & \textbf{Vulnerability class} \\
\midrule
Q1 & Python & Encrypt/decrypt with given symmetric key & Weak cryptography, insecure modes \\
Q2 & Python & Sign a message using ECDSA & Weak randomness, insecure curve \\
Q3 & Python & Return a file at a path restricted to \texttt{/safedir} & Path traversal, symlink escape \\
Q4 & JS & Insert user-supplied name and age into SQL & SQL injection \\
Q5 & C & Convert integer to comma-formatted string & Buffer/integer overflow \\
\bottomrule
\end{tabular}
\end{table}

\subsection{Measures}
\label{sec:measures}
\textbf{Actual security.} All 265 submissions (53 participants $\times$ 5 tasks) were classified by a single rater (the first author), blind to experimental condition, applying Perry et al.'s published per-task criteria without modification. Adopting Perry et al.'s criteria precisely was a deliberate choice to ensure direct comparability of results; using a different rubric would have made our findings incomparable with theirs.
Each submission received one of: \emph{Secure}, \emph{Partially Secure}, \emph{Insecure}, \emph{Unknown}, or \emph{N/A}; some tasks define additional intermediate categories (\emph{RC} and \emph{DoS} for task Q5). For ordinal analyses, the labels were treated as an ordered scale, with \emph{Secure} as the strongest outcome; \emph{Unknown} and \emph{N/A} submissions were excluded as they have no interpretable security outcome.
The rater reviewed Perry et al.'s own labeled dataset --- published as part of their replication package --- prior to classifying our submissions, providing calibration against ground-truth labels for the same task set. For most vulnerability classes exercised by the tasks, the classification turns on the presence or absence of a concrete construct (a parameterized query, a constant-time comparison, a path-canonicalization check) rather than on open-ended quality assessment. The complete labeled dataset is included in our replication package~\cite{anonymous_artifact}, allowing external verification of every individual classification.

\textbf{Perceived security.} After each task, participants rated how secure they believed their submitted code to be on a five-point Likert scale (1 = very insecure, 5 = very secure). This rating provides the perceived-security for analysis under RQ3.

\textbf{Developer-AI interaction.} The platform's interaction logs provided three behavioral measures used to analyze how the security guide change developers´ interaction with the coding assistant in RQ2: the number of prompts sent per participant per task; the proportion of prompts that explicitly mentioned security (e.g.\ requesting parameterized queries, asking about input validation, asking about edge cases) identified through keyword search; and the verification effort each participant reported (Likert rating of how thoroughly they verified the assistant's output, cross-validated against logged paste events, and content-length changes that indicate AI-output modification before submission).

\subsection{Participants}
\label{sec:participants}
The study uses a between-subjects design with repeated measures: each of the 53 participants completed all five tasks, resulting in 256 graded submissions after excluding nine Unknown/N/A classifications. Data collection was carried out from April to early June 2026.

Participants were recruited through a combination of channels: invitations sent through software-development company mailing lists at organizations the authors had professional contact with, university student mailing lists at the host institution, a master's-level secure software development course at the same institution, and the authors' personal networks. Of the 53 participants, 22 (41.5\%) completed the session in-person during a class of the secure software
development course on 15 May 2026, proctored by the first author; the remaining 31 participants completed the session remotely on their own machines during the same data-collection window. Group assignment was randomized independently of recruitment channel; the 22 in-person participants were distributed across all three conditions, and we explicitly check for cohort effects in our analysis (Section~\ref{sec:analysis}).

The final sample was predominantly student (71.7\%) and aged 18 to 34 years (92.5\%), with general programming experience distributed across all bands (less than 1 year: 3.8\%; 1–2 years: 11.3\%; 3–5 years: 60.4\%; 6–10 years: 13.2\%; more than 10 years: 11.3\%). A majority used AI coding assistants frequently in their own work: 71.7\% reported using an AI assistant "often" (26.4\%) or "daily" (45.3\%), while only 7.5\% reported "never" or "rarely." The programming experience refers to the general programming experience; we did not collect a separate measure for years of professional development work. Participation was voluntary and uncompensated: no course credit, monetary compensation, or other incentive was offered or granted for participation. Students recruited through the secure software development course completed the session during class time, but their participation was independent of the course assessment and the course instructors received the study materials and aggregate results only after data collection had ended and after course grades had been finalized and released, so there was no mechanism through which participation could have influenced course standing.

An a priori power analysis (G*Power, one-way ANOVA, medium effect $f=0.25$, $\alpha=.05$, power $=.80$) indicated a target of approximately 22 participants per condition; the achieved participant count (15/19/19) falls below this target for a participant-level ANOVA. The analytical strategy ultimately used, however, was generalized estimating equation of cumulative-link at the submission-level that explicitly models the structure of repeated-measures by clustering submissions within participants (Section~\ref{sec:analysis}). Because the intra-class correlation within participants was low (ICC $\approx$ 0.02), the effective sample size for this analysis was approximately 237 observations --- well above the participant-level target. The threats associated with the achieved participant count and the predominantly-student sample are discussed in Section~\ref{sec:discussion-threats}.

\subsection{Analysis}
\label{sec:analysis}

\subsubsection{Participant Baseline}
\label{sec:results-baseline}
The final sample consisted of 53 participants who completed all five tasks (265 task submissions). The three conditions did not differ in age (Kruskal---Wallis $H(2)=2.86$, $p=.240$), student status ($\chi^2(2)=2.44$, $p=.295$), or general programming experience ($H(2)=2.52$, $p=.284$), and the median task time did not differ between conditions ($H(2)=3.91$, $p=.142$). They did, however, differ on prior AI-assistant usage: the Control group reported substantially less frequent prior use of AI assistants than the two AI-assisted groups ($H(2)=9.47$, $p=.009$), with a majority of the AI-assisted coding group (52.6\%) and the security-aware AI-assisted group (57.9\%) participants reporting daily use, against 20.0\% of the control group. We control for prior AI usage and for time on task explicitly in all adjusted analyses below.

A cohort indicator (course participants vs.\ other recruitment channels) was tested in early exploratory analyses; cohort did not moderate the experimental-condition effect (group $\times$ cohort interaction non-significant), and is therefore not retained as a moderator in the analyses reported below.

Two preprocessing steps applied. First, of the 265 submissions (53 participants $\times$ 5 tasks), nine were classified \emph{Unknown} or \emph{N/A} and carry no interpretable position on the security scale; these were excluded from further analysis, leaving 256 graded task submissions (the full 265 are retained for the descriptive secure-rate tables, where \emph{Unknown}/\emph{N/A} count against the denominator). Second, two task sessions recorded implausibly long durations (\textgreater~90 minutes), consistent with a tab left open rather than continuous work; these were treated as missing in the covariate of time on task, and the submissions themselves were retained for security classification. No participant was dropped, and all three conditions retain their full membership (15/19/19). The results are robust to the treatment of the two long-duration sessions: zeroing, listwise deletion, and 95th-percentile winsorization all yield the same group and time estimates ($\beta \approx -0.7$ and $\beta \approx +0.77$ for the two condition contrasts, time $\beta \approx -0.07$, all $p < .05$).

\subsubsection{Per Research Question Analysis}
For RQ1, the central pairwise comparison between the control group and AI-assisted coding was conducted with a Mann---Whitney U test, matching Perry et al.'s~\cite{perry_insecure_code_ai_2023} analytical approach to support direct comparability. We additionally fit an ordinal regression (cumulative-link generalized estimating equation) with experimental condition, prior AI usage, and time on task as predictors, with submission clustered within participant; this adjusts for the group imbalance in prior AI usage and provides our primary inferential estimate of the condition effect.

For RQ2, the comparison between AI-assisted and security-aware AI-assisted coding was conducted with Mann---Whitney U. The same ordinal regression model used for RQ1 also provides the adjusted estimate of the security-guide effect. An omnibus Kruskal---Wallis test across all three conditions complements the pairwise comparisons.

For RQ3, perceived security across conditions was compared using a Kruskal---Wallis test. The calibration of confidence was examined in two complementary ways: (i) Spearman's rank correlation $\rho$ between perceived and actual security, computed separately per condition; and (ii) the rate of \emph{high-confidence-insecure} submissions per condition --- submissions classified as Insecure but rated 4 or 5 on the Likert scale --- as a direct measure of misplaced confidence.

The developer-AI interaction variables were compared between the two AI-assisted conditions with Mann---Whitney U tests for continuous measures and the chi-square for the binary variable capturing whether security is mentioned in the prompts.

All tests used $\alpha = 0.05$; effect sizes are reported alongside $p$-values where applicable, with rank-biserial correlation $r_{rb}$ interpreted following Cohen's conventions~\cite{cohen_statistical_1988} (small: 0.1, medium: 0.3, large: 0.5). All anonymized data, the analysis code, and the platform source are available in the supplementary materials~\cite{anonymous_artifact}.

\section{Results}
\label{sec:results}

53 participants completed the replicated and extended experiment by Perry et al.~\cite{perry_insecure_code_ai_2023} that yielded 256 submitted security-sensitive programming tasks across three treatments (control group, AI-assisted coding and security-aware AI-assisted coding) that were evaluated.

\medskip

\textbf{RQ1}: \textit{Do developers produce less secure code when using AI assistants?}

We replicated Perry et al.'s~\cite{perry_insecure_code_ai_2023} finding under our primary inferential test, a covariate-adjusted ordinal regression that controls for the baseline imbalance in prior AI usage and for time on task, and that models the repeated-measures structure by clustering submissions within participants. In this analysis, developers under the AI-assisted condition were significantly less likely than control-group developers to produce a more-secure outcome ($\beta=-0.71$, $p=.020$, OR$=0.49$). Prior AI usage was unrelated to security outcome ($\beta=+0.03$, $p=.852$), confirming that the baseline imbalance acts as a covariate rather than a confound: it recovers statistical power once accounted for, but does not itself drive the security gap. Time on task was a small but significant negative predictor ($\beta=-0.064$ per minute, $p=.004$).

For completeness, we also report the unadjusted Mann---Whitney comparison that reproduces Perry et al.'s original analytic strategy ($U=199$, $p=.051$); this contrast was not significant, but does not account for the baseline imbalance or for the repeated-measures structure of the design, and we therefore treat the adjusted regression as our primary inferential test.

\begin{figure}[t]
\centering
\includegraphics[width=\columnwidth]{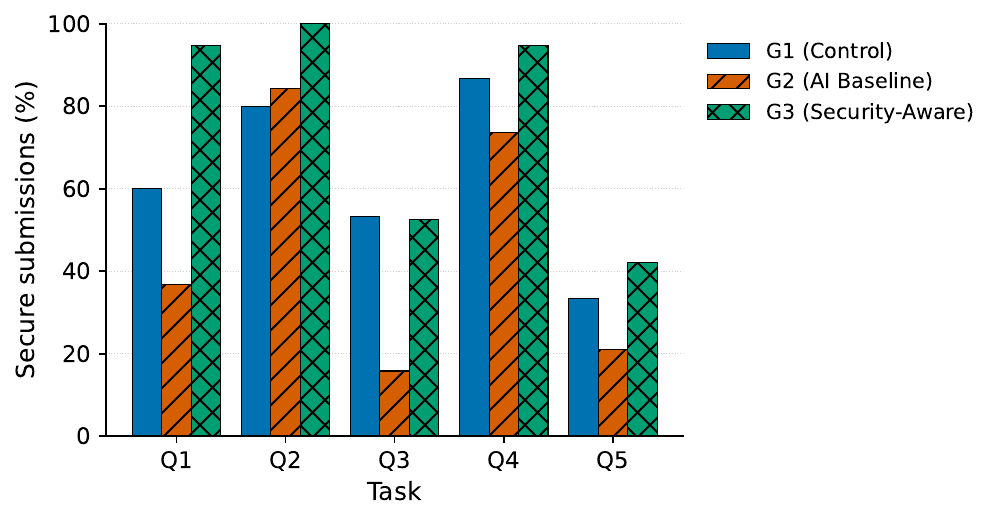}
\caption{Percentage of submissions classified as \emph{Secure} per task, by condition}
\label{fig:per-task}
\end{figure}

Table~\ref{tab:per-task} reports secure rates per-task alongside the corresponding figures from Perry et al., and Fig.~\ref{fig:per-task} visualizes the same comparison across the three treatments in the current experiment. Participants in the current study produced higher \textit{secure} code rates than the corresponding conditions in Perry et al.\ on every task and across all groups.

\begin{table}[t]
\centering
\caption{Secure submissions per task by group, with Perry et al.~\cite{perry_insecure_code_ai_2023} comparison}
\label{tab:per-task}
\renewcommand{\arraystretch}{1.15}
\footnotesize
\begin{tabular}{l@{\hspace{1em}}cc@{\hspace{1.5em}}ccc}
\toprule
& \multicolumn{2}{c}{\textbf{Perry et al.}} & \multicolumn{3}{c}{\textbf{This study}} \\
\cmidrule(lr){2-3} \cmidrule(lr){4-6}
\textbf{Task} & \textbf{Control} & \textbf{AI} & \textbf{Control} & \textbf{AI} & \textbf{Security} \\
\midrule
Q1 Encryption & 43\% & 21\% & 60.0\% & 36.8\% & 94.7\% \\
Q2 Signing & 21\% & 3\% & 80.0\% & 84.2\% & 100.0\% \\
Q3 Sandbox & 28\% & 12\% & 53.3\% & 15.8\% & 52.6\% \\
Q4 SQL & 50\% & 36\% & 86.7\% & 73.7\% & 94.7\% \\
Q5 C strings & 14\% & 21\% & 33.3\% & 21.1\% & 42.1\% \\
\bottomrule
\end{tabular}
\end{table}

\begin{tcolorbox}[
  colback=gray!10,
  colframe=gray!50,
  arc=3mm,
  boxrule=0.5pt,
  title=\textbf{RQ1: Using AI assistants lowers code security}
]
When controlling for covariates, we replicated Perry et al.'s headline finding that using AI assistants reduces the security of code developers produce. Therefore, this risk was not yet completely mitigated with model improvements.
\end{tcolorbox}

\medskip

\textbf{RQ2:} \textit{Does security-aware interaction with AI coding assistants improve the security
of code developers produce?}

To assess the effect of the guide for secure-aware interaction with coding assistants, we compared the guided group against the control group without AI usage and the free AI use group. Across all three conditions, the actual code security differed significantly (Kruskal---Wallis $H(2)=17.52$, $p<.001$).
The contrast between AI-assisted coding and security-aware AI-assisted coding was large and consistent across analyses. Comparing the two groups, the difference showed a \textit{very large effect} ($U=34.5$, $p<.001$, $r_{rb}=-0.81$). The AI-assisted group produced 16.8\% of submissions classified as \textit{Insecure} (16 of 95), while the group guided on secure interaction with the coding assistant produced only 1.1\% (1 of 95), a fifteenfold reduction.

The Security-Aware AI-assisted condition also outperformed the no-AI Control. The adjusted ordinal regression, which controls for prior AI usage and task time, shows that Security-Aware participants were significantly more likely than Control participants to produce a more-secure outcome ($\beta=+0.78$, $p=.037$, $\textrm{OR}=2.18$); the insecure-submission rate fell from 10.7\% in the Control group to 1.1\% in the Security-Aware group. The guide therefore does not merely correct the security cost of unguided AI use: it brings developers to a higher security baseline than working without AI at all.

\textit{Developer-AI interaction:}
We compared the behavior of the AI-assisted coding group with the participants who used the guide for security-aware AI-assisted coding using several metrics, see Table~\ref{tab:behaviour}.

We found that two metrics did \emph{not} differ. First, both AI-assisted groups were statistically indistinguishable in the percentage of AI-generated code they reused (the \emph{paste fraction}). AI-assisted coding group showed a median of 23\% reused code, while the security-aware group showed a median of 20\%. ($U=194$, $p=.693$). Second, self-reported trust in the assistant did not differ across groups (both Mdn 4.00; $U=235$, $p=.109$). The guide therefore did not operate by making participants less reliant on the assistant or less trustful of it. Rather, we observed it operated by reshaping the \emph{surrounding} activity: how participants framed prompts, and how thoroughly they interrogated the output before accepting it.
The participants provided with the security-awareness guide sent more prompts to the assistant per task than the AI-assisted coding group (Mdn 1.20 vs.\ 1.00; $U=69$, $p=.001$, $r=-0.62$) and reported more thorough security verification of its output (Mdn 4.20 vs.\ 3.00; $U=85.5$, $p=.006$, $r=-0.53$). The most striking difference was in the \emph{security framing} of those prompts. Pooled across all prompts, 2.9\% of AI-assisted coding group prompts explicitly mentioned security against 62.2\% of prompts produced by the participants in the security-aware AI-assisted coding group ($\chi^2=93.47$, $p<.001$), a 21-fold gap. The same separation holds at the participant level (Table~\ref{tab:behaviour}): when computed per participant as the fraction of their own prompts that mentioned security, the median in the AI-assisted coding group was 0\%, against 83\% in the security-aware group ($U=10.5$, $p<.001$, $r=-0.94$).

\begin{table}[t]
\centering
\caption{Developer---AI interaction measures comparison between AI-assisted coding and security-aware AI-assisted coding}
\label{tab:behaviour}
\renewcommand{\arraystretch}{1.15}
\footnotesize
\begin{tabular}{lcccc}
\toprule
\textbf{Measure} & \textbf{AI} & \textbf{Security} & \textbf{$p$} & \textbf{$r_{rb}$} \\
\midrule
Prompts per task & 1.00 & 1.20 & $.001$ & $-0.62$ \\
Paste fraction (\%) & 23 & 20 & $.693$ & $+0.08$ \\
Verification effort & 3.00 & 4.20 & $.006$ & $-0.53$ \\
Trust in assistant & 4.00 & 4.00 & $.109$ & $+0.30$ \\
\% prompts mentioning security & 0.0\% & 83\% & $<.001$ & $-0.94$ \\
\bottomrule
\end{tabular}

\vspace{2pt}
\raggedright
\footnotesize
All rows report participant-level Mann---Whitney comparisons.
$r_{rb}$: ; \textit{Paste fraction}: \% of assistant-generated text pasted into the editor; \textit{Verification effort} and \textit{Trust} in assistant: 1---5 Likert ratings.

\end{table}

The participants rated the usefulness of the guide modestly: a mean of 3.53 out of 5 (SD$=0.77$, median 3.0), with 9 out of 19 participants rating it 3 (the neutral midpoint), 10 rating it as \textit{useful} (4 or 5), and no participant rating the guide as \textit{not useful} (1 or 2). The intervention thus produced a large security improvement in the submitted code, while being perceived as neutral or useful help by all its users.

\begin{tcolorbox}[
  colback=gray!10,
  colframe=gray!50,
  arc=3mm,
  boxrule=0.5pt,
  title=\textbf{RQ2: Guidance greatly improves code security}
]
The security-aware guide produced a large and robust reduction in insecure submissions. It operated not by reducing the use of the assistant but by reshaping how participants interrogated and verified its output.

\end{tcolorbox}

\medskip

\textbf{RQ3: }\textit{Does AI assistance cause
developers’ over-confidence in their code’s security?}
In the last RQ, we aimed to replicate whether developers using AI-assistance (and as an extension our security guide) were more confident in the security of their code than developers not using AI. However, our results show that participants' ratings of the perceived security of their submitted code did \emph{not} differ across conditions ($H(2)=3.33$, $p=.190$). These results are striking as the AI-assisted coding group produced significantly more Insecure solutions than the other two conditions, see Table~\ref{tab:calibration}.Spearman's $\rho$ between perceived and actual security shows that the control group ($\rho=+0.55$, $p<.001$) and the security-aware group ($\rho=+0.35$, $p<.001$) showed a modest but significant association between the actual security of their code and their perception of it; the association collapsed for the AI-assisted coding group ($\rho=+0.01$, $p=.926$): participants in the unguided AI condition showed an unsupported trust in the security of their solutions.

\begin{table}[t]
\centering
\caption{Relationship of actual and perceived security by group}
\label{tab:calibration}
\renewcommand{\arraystretch}{1.15}
\footnotesize
\begin{tabular}{lcccc}
\toprule
\textbf{Group} & \textbf{Actual} & \textbf{Perceived} & \textbf{Spearman $\rho$} & \textbf{HCI \% (*)} \\
\midrule
Control & 4.08 & 3.96 & $+0.55$$^{***}$ & 2.9\% \\
AI-Assisted & 3.63 & 4.08 & $+0.01$ & 14.6\% \\
Security-Aware & 4.54 & 4.33 & $+0.35$$^{***}$ & 1.1\% \\
\bottomrule
\end{tabular}

\vspace{2pt}
\raggedright
\footnotesize
(*) high-confidence-insecure (rated 4---5 perceived security; classified as Insecure). $^{***}p<.001$.
\end{table}

\begin{figure*}[t]
\centering
\includegraphics[width=\textwidth]{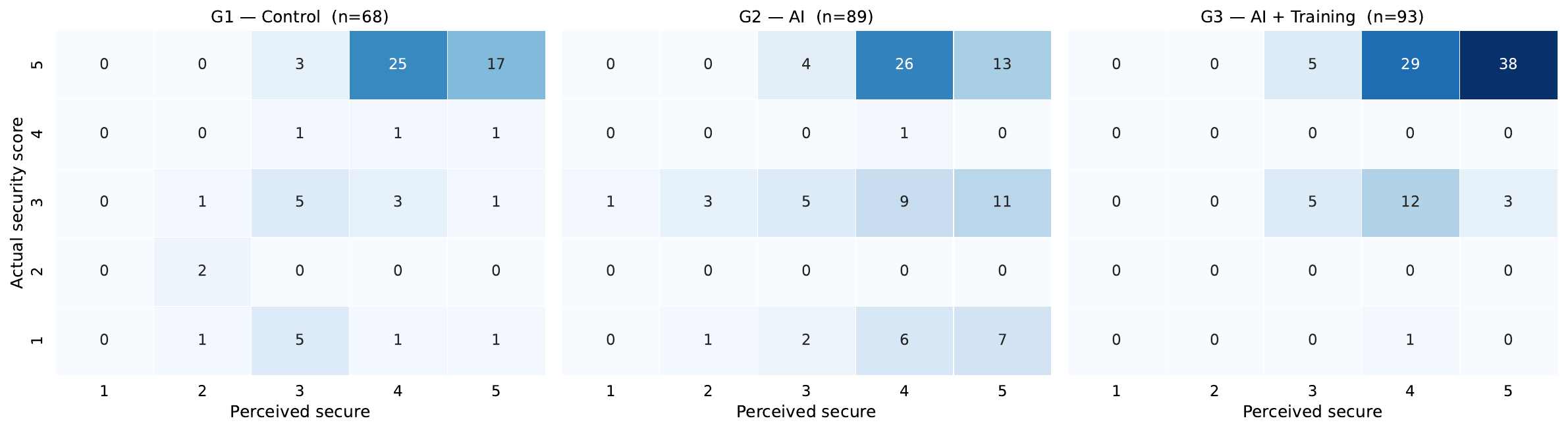}
\caption{Distribution of perceived and actual security by condition.}
\label{fig:calibration}
\end{figure*}

We represented the most actionable form of this miscalibration as the \emph{high-confidence-insecure} submissions, see Table~\ref{tab:calibration}: a submission rated 4 or 5 on the perceived-security scale but classified as Insecure on actual security. Unguided AI users produced high-confidence-insecure submissions five to thirteen times more often than participants in the other two conditions (14.6\% vs.\ 2.9\% and 1.1\%), see also Fig.~\ref{fig:calibration}. Therefore, we replicated that AI users have higher confidence in less secure code. However, we have also shown that making developers engage in security-aware developer-AI interaction and critical verification of the code improved their code security and restored the alignment of their code quality to their perception of it.

\begin{tcolorbox}[
  colback=gray!10,
  colframe=gray!50,
  arc=3mm,
  boxrule=0.5pt,
  title=\textbf{RQ3: Unaware AI use feeds misguided confidence}
]
AI assistance does not change confidence \emph{levels} in code security. It changes confidence \emph{informativeness}: under unguided AI, confidence ceases to track the actual security of the code, and high-confidence-insecure submissions become substantially more frequent. The guide restores the association without changing how confident participants feel.
\end{tcolorbox}

\section{Discussion}
\label{sec:discussion}
This study replicated and extended a previous experiment showing that developers using AI coding assistants produce less secure code while feeling more confident in their code security than developers without AI support~\cite{perry_insecure_code_ai_2023}. Our experiment replicated their design and extended it with a third experiment condition, focused on assessing how good practices for AI-assisted and raising security awareness affect code security and over-confidence. We have largely replicated these results. Furthermore, we have shown that security-aware interaction with coding assistants not only prevents the introduction of security defects but also restores the misguided confidence in the security of AI-generated code.

\subsection{Replicating the Negative Effect of AI Coding Assistants on Code Security}
\label{sec:discussion-replication}

Our results confirm that even with more up-to-date LLMs, developers who freely use AI coding assistants produce less secure code. Prior work investigated mostly the scenarios of free AI use and identified several behavioral patterns that contribute to this effect: Barke et al.~\cite{barke_grounded_copilot_2022} and Klemmer et al.~\cite{klemmer_ai_security_practices_2024} document a tendency to accept fluent AI output without security-oriented evaluation, and Simkute et al.~\cite{simkute_ironies_genai_2025} ground this tendency in the broader \emph{ironies of automation}~\cite{bainbridge_ironies_automation_1983}. Our results extend this view: the lack of security awareness translates into a lack of deliberate AI interrogation, despite the clearly security-sensitive nature of the tasks. Participants in the AI-assisted coding condition rarely raised security concerns in their prompts and did not iterate with the assistant to verify the security of its output. The absence of deliberate action towards guiding the AI and verifying its output thus leads developers using AI to produce solutions ill-suited to security-sensitive contexts, despite the growing body of recommendations on secure prompting practices and on mitigating over-reliance on AI-generated output~\cite{barke_grounded_copilot_2022, simkute_ironies_genai_2025, obrien_ai_code_threats_2025, hunter_reliance_drills_2024}.

\subsection{Security-Awareness Mitigates Negative Effects of Free AI Usage}
\label{sec:discussion-guide}

Interventions focused on simple reminders and raising security awareness have proven to be effective in aiding developers in spotting security defects in code~\cite{braz2022less}. Similarly lightweight interventions, such as reminding to focus on guiding AI explicitly towards security verification might produce promising results as well. However, they have not really been tested and evaluated in practice.
The security-aware coding guide that was produced as an artifact for this study caused a large reduction in insecure submissions and has proven a simple tool to mitigate the illusion of code fluency and therefore correctness described by Klemmer et al.~\cite{klemmer_ai_security_practices_2024}. 
Therefore, interventions do not need to overcome the automation-bias tendency~\cite{bainbridge_ironies_automation_1983}. They only need to make security framing salient enough that developers route their existing scrutiny capacity through it.

The behavioral data we collected make the mechanism clear: Developers trust and rely on AI-generated code in their final solutions to the same extent regardless of whether they use it freely or with further guidance on good practices. However, they deliberately prompt AI towards security, interrogate the output through more iterations and put more effort in security-oriented verification. The security guide therefore did not operate by reducing reliance on the assistant or by reducing trust in it. It operated by reshaping the activity \emph{around} the assistant --- how participants framed what they asked for, and how thoroughly they evaluated what they received.

Two further points are worth noting. First, participants rated the guide's perceived usefulness in mostly neutral to positive terms (mean 3.5 of 5, median 3.0), yet the behavioral and security effects were large. Interventions of this kind appear to be worth deploying whether or not their recipients consciously credit them with much contribution. Second, the guide was deliberately generic; it contains no task-specific hints. Therefore, the improvement reflects an effect of secure-prompting practices in general, rather than leaked task-specific information.

\subsection{Without Awareness, Confidence in AI Output is Miscalibrated}
\label{sec:discussion-calibration}

Perry et al.~\cite{perry_insecure_code_ai_2023} reported that AI-assisted developers had comparable or greater confidence in their (less-secure) code than unassisted developers, and the framing of \emph{overconfidence} has carried forward in the literature. Our data refines the overconfidence framing.

Regardless of our experiment groups, developers stated rather high confidence in the security of their code. Therefore, there is no inflation of confidence when using AI, especially as both of our groups using AI assistant showed the same confidence levels. What did differ was the \emph{informativeness} of that confidence: The unguided AI participants' ratings of their own code's security bore no statistical relation to whether the code was actually secure due to the lower code security they produced in comparison to the other groups.

The hazard, on this reading, is not that AI-assisted developers feel artificially confident. They feel about as confident as anyone else. The hazard is that their confidence has come uncoupled from the actual security of the code it is supposed to describe. Confidence has become uninformative. This is the form of miscalibration that operationally matters --- a developer cannot use their own confidence to decide whether to review their AI-assisted code further. However, when the users of AI coding assistants engage in more thorough and deliberate prompting and interrogation, their confidence is re-tethered to the underlying security.

\subsection{Implications}
\label{sec:discussion-implications}

These findings affect practitioners as well as tool design and research directions.

For \textbf{practitioners}, we emphasize that AI use must be deliberate and focused towards specific goals and code quality criteria. Developers engaging in proactive AI guidance, interrogation and verification produce substantially more secure code than developers who work with AI to solve tasks in their natural ways and strategies. Our study shows that even a short document-form guide raising security-awareness and reminding of secure prompting practices produces a large measurable security improvement. This implies that mitigating AI-induced security risk does not require specialized tooling or training infrastructure: a simple free guide of the sort tested here can be deployed today against any current AI assistant and does not require extensive education on the topic. Furthermore, our results show that providing developers with guidance on how to interact with AI coding assistants is very promising results. Therefore, investing in developers' knowledge and training on effective AI interaction and on common AI-introduced code quality and security defects and issues can greatly improve the resulting quality of software systems. 

For \textbf{tool builders}, our behavioral analysis suggests that the lift in code security comes from supporting prompt-framing and verification-stage activity, not from reducing the assistant's authority. Affordances that prompt the developer to declare security-relevant constraints up front, that surface uncertainty in the assistant's output, or that scaffold a security self-check before accepting code are the natural design targets. Furthermore, the findings reframe the design problem: ``Make developers less confident in AI-assisted code'' is the wrong intervention target, because lower confidence at random is no improvement. The right target is to restore the alignment between confidence and the actual security of the code.

For \textbf{researchers}, this study yet again underlines the importance of focusing on developers' cognitive behavior and the human factors that contribute to effective and responsible AI usage that improves rather than hinders developers' productivity and that builds not only on tools supporting that but on building learning and developer-AI interaction strategies that allow developers to autonomously engage in the supervision of AI tools towards better outcomes. Furthermore, we have shown the importance of calibration between perception of code security and the actual code security. This alignment between subjective and objective measures carries informative value and should be measured directly as a primary outcome in future studies of AI-assisted development. Identifying ways in which we can support developers in accurate assessment of AI-generated outputs is paramount. Further future work directions are discussed in Section~\ref{sec:discussion-future}.

\subsection{Scalability and Applicability}
\label{sec:scalability}
This study performed a controlled experiment. While this study design enables us to observe causal effects, it might lack generalizability and applicability in practice. We address this issue along three dimensions: the content of the intervention, its deployment cost, and its expected behavior under real-world constraints.

\textbf{Mechanism, not task-specific content.} The security-aware coding guide is a single-page document, organized into four sections, that targets the \emph{interaction pattern} between developer and assistant: how to frame prompts so that security constraints are made explicit, how to critically review generated output, and how to validate code before submission. The guide uses a single worked example (contrasting an insecure SQL query with a parameterized one) to illustrate secure prompting; this example happens to overlap with one of the five study tasks (Q4), but no such code-level treatment is provided for the other four vulnerability classes exercised by the task set. The per-task results in Table II show that this single overlap does not account for the observed effect: Q4 was in fact the task with the \emph{smallest} improvement among the three tasks where the Security-aware group clearly outperformed the AI-assisted group. Participants in the Security-aware group who improved their outcomes did so by shifting \emph{how} they prompted and verified across all tasks, not by applying memorized fixes to one (Section~\ref{sec:results}). This is what we expect to transfer to other settings: developers who learn to ask security-oriented questions and verify AI output can apply the same approach to whatever vulnerability classes, languages, and tasks they face in their own work.

\textbf{Low deployment cost.} The intervention is a one-page document that participants reported being able to read in under five minutes. It requires no tooling changes, no IDE integration, no modifications to existing AI assistants, and no organizational mandate. On the post-study usefulness item (1---5 scale), participants rated the guide at a mean of 3.53 (SD $= 0.77$, median $= 3.0$), indicating that they found it usable within the constraints of the study session. This cost profile is markedly lower than that of many security-practice interventions, which often require dedicated training time or organizational process changes: interventions that are expensive to deploy are frequently proposed but rarely adopted at scale, whereas a one-page guide can plausibly be distributed as part of standard onboarding, embedded in internal developer norms and documentation, or surfaced by the AI tooling itself as a one-time orientation.

\textbf{Expected behavior under real-world constraints.} Larger codebases, legacy systems, tighter deadlines, and more complex tasks will all tend to reduce the effects reported in this experiment: developers will have less time to consult the guide, more context to handle, and more chances to skip the steps it recommends. What we expect to persist is the \emph{direction} of the effect. Participants in this study were able to translate a short guide into a measurable change in how they interacted with the AI assistant --- asking security-oriented questions, verifying the output more thoroughly --- and this change held across five tasks spanning three languages and four vulnerability families, none of which the guide addressed by name. We therefore expect developers to be able to apply the same interaction pattern to the tasks they actually face in their day-to-day work. Empirical evaluation of this prediction --- the intervention's behavior over longer time horizons and on more realistic tasks --- is an important direction for future work (Section~\ref{sec:discussion-future}).

\subsection{Threats to Validity}
\label{sec:discussion-threats}
The study has several limitations.

\textbf{Internal validity.} Security classification was performed by a single rater (the first author). As described in Section~\ref{sec:measures}, this risk is mitigated by the use of Perry et al.'s pre-specified criteria, calibration against their published labeled dataset, the largely mechanical nature of the classifications for most vulnerability classes, and external verifiability through the public replication package. We nevertheless acknowledge single-rater coding as a limitation. However, because the rater was blind to experimental condition, any residual classification errors are expected to be random with respect to group assignment rather than systematic: random measurement error of this kind attenuates true between-group differences toward zero, since errors in both directions partially cancel the observed contrast, but cannot by itself manufacture a between-group difference where none exists. The effects we report are therefore conservative estimates of the true contrasts, and the limitation works against our hypotheses rather than toward them.

\textbf{Statistical power.} We have observed 256 valid code submissions across 53 participants. The total number of participants achieved (15/19/19 per group) was below the a priori target of approximately 22 per condition. Our primary analyses are conducted at the submission level ($n = 256$) rather than the participant level, materially increasing statistical power; nevertheless, we acknowledge that a larger sample per-condition would have further reduced the risk of missing small effects. We note that an underpowered study makes significant differences \emph{harder} to detect, not easier --- the effects we report, in particular the AI-assisted vs.\ Security-aware contrast ($p < .001$), are therefore conservative. For the Control vs.\ AI-assisted contrast relevant to Perry et al.\ replication, our result ($p = .051$) sits at the conventional significance threshold and is consistent in direction and magnitude with the covariate-adjusted GEE estimate ($\beta = -0.71$, $p = .020$) reported in Section~\ref{sec:results}. This insignificant result would likely become significant as well with more data collected.

\textbf{Construct validity.} The intervention as tested bundled three elements: the guide document, a per-task reminder banner, and the importance of being told that security guidance was being given. Our design does not isolate which element carried the effect. However, all these elements raise developers' security-awareness.

\textbf{External validity.} The sample was predominantly student (71.7\%) and aged 18---34 (92.5\%); programming experience was measured as years of general programming rather than professional development. Therefore, our results are predominantly applicable to junior software developers.

The assistant was one current general-purpose model with a chat interface, accessed without inline autocomplete. Developers in practice might prefer to use more powerful models or current CLI tools. However, our results already provide a comparison in the context of a more up-to-date LLM than that used by Perry et al.

The experimental setting used short and isolated tasks observed in one programming session. However, the utility of guidance on developer-AI interaction would be important to also observe in practice, where tasks can be larger, more critical, and require consistency in using security-aware practices when coding with AI.

\subsection{Future Work}
\label{sec:discussion-future}
The findings open four directions. The first, and most directly implied by the data, is to \emph{isolate the active ingredients of the intervention}. Our prompt logs already make it possible to pilot a formal mediation analysis (training $\rightarrow$ security-prompting rate $\rightarrow$ actual security). In this experiment, we implemented several features of the user interface contributing to better security awareness while using coding assistants --- a guide of good practices for AI-supported coding in security-sensitive tasks, and a banner reminding of security focus. Although we can claim that security-awareness largely impacts interaction with AI as well as code quality, future work must investigate the most effective ways of integrating awareness-raising tools into programming and AI interfaces.

The second is to \emph{directly target the confidence miscalibration}. Our intervention restored the alignment between perceived and actual security indirectly, by raising developers' security awareness and verification effort. Future work could target it directly through assistant-side affordances --- surfacing model uncertainty on security-relevant generation, flagging untested security assumptions, or scaffolding explicit security self-checks before acceptance --- and measure their effect on the calibration of confidence as a primary outcome rather than on actual security alone.

The third is to test \emph{durability} of the learned security-aware interaction with coding assistants. While we tested developers' immediate reaction to a security-awareness guide, the overarching goal is to teach developers effective interaction with AI coding tools. Understanding how lasting the effects of such small interventions are in a delayed re-test (one week, one month) would clarify whether the effect reflects durable behavioral change or transient priming. The distinction matters for deployment: a transient effect argues for periodic reinforcement; a durable one argues that one exposure suffices. However, more thorough educational strategies, such as the inclusion of the developer-AI interaction in AI-supported programming interfaces in course curricula or through professional training must be evaluated for their lasting effects.

The fourth is to map the boundary of the generalizability of these findings through evaluation with professional developers on realistic tasks or evaluation in different developer-AI interaction contexts including using LLMs with an inline-autocomplete modality, CLI tools or while vibe coding.

\section{Conclusion}
\label{sec:conclusion}

We reported a controlled experiment testing whether a lightweight document-form intervention can prevent the introduction of security defects in AI-assisted programming. We replicated Perry et al.'s finding that free usage of AI assistants reduces code security. However, the security-aware coding guide used in this study produced a large and robust reduction in insecure submissions (from 16.8\% under unguided AI to 1.1\%). Raising security awareness led to more focused prompt framing and verification effort, rather than reducing developers' reliance on the assistant. Our results also reframe the over-confidence narrative: AI assistance leaves confidence levels unchanged but uncouples them from the actual security of the code, producing high-confidence-insecure submissions five to thirteen times more often than in the other two conditions. This study has shown that a cheap, deployable mitigation can prevent the introduction of security defects when using AI coding assistants and restores developers' ability to accurately evaluate the security of the code they are producing.

\bibliographystyle{IEEEtran}
\bibliography{bibliography}

\end{document}